\documentclass[11pt]{article}
\usepackage[T1]{fontenc}
\usepackage{lmodern}
\usepackage[letterpaper,margin=0.92in]{geometry}
\usepackage{amsmath,amssymb,graphicx}
\usepackage[colorlinks=true,linkcolor=black,citecolor=black,urlcolor=blue]{hyperref}
\hypersetup{
  pdftitle={Optimization of artificial viscosity using automatic differentiation in Lagrangian hydrodynamics},
  pdfauthor={Roxana Bujack and Mikhail Shashkov}
}

\newcommand{\dt}{\Delta t}
\newcommand{\orig}{J_{\mathrm{orig}}}
\newcommand{\score}{J_{\mathrm{opt}}}

\title{\bfseries Optimization of artificial viscosity using automatic differentiation in Lagrangian hydrodynamics}
\author{\normalsize Roxana Bujack \qquad Mikhail Shashkov}
\date{}
\begin{document}
\maketitle
\begin{abstract}
When a shock passes through a gas, the density rises abruptly. A simulation can produce oscillations behind this sharp front. Adding pressure where the gas compresses suppresses these oscillations, but too much of this artificial viscosity spreads the front over many cells. How much artificial viscosity should we use to reproduce the shock? For two flows with known solutions, we use automatic differentiation to calculate how changing the viscosity affects the accuracy of the predicted density. We compare five ways to calculate these derivatives. The first uses finite differences directly to the original, piecewise differentiable simulation. The second applies automatic differentiation to it. The third uses smooth approximations for selected operations that lack a derivative at some inputs. The fourth holds selected quantities fixed only when working backward through the original simulation to calculate derivatives. The fifth uses a smooth viscosity law adapted from related work. We then test each choice of viscosity in the original simulation. From the same starting values, differentiating the original simulation gives the smallest density error on both flows. Compared with published defaults, the error falls by 89\% for an isolated shock and 31\% for a shock tube.
\end{abstract}

\section{Introduction}
Predicting how a gas responds to a sudden pressure change is a basic problem in fluid dynamics~\cite{toro2009}. In a shock tube, for example, a diaphragm separates gases at different pressures. When the diaphragm breaks, gas on the high-pressure side expands and drives a shock into the gas on the other side. The position of the shock tells us how far the disturbance has traveled. The density behind it tells us how much the gas has been compressed. A simulation must reproduce both using cells of finite width.

We use a Lagrangian solver, in which the cells move with the gas~\cite{albright}. As the edges of a cell approach one another, the solver adds a pressure that resists compression and converts kinetic energy into internal energy~\cite{vnr}. This added pressure is called artificial viscosity. Its strength depends on how fast the cell edges approach each other. There are different approaches to model artificial viscosity~\cite{albright}. We use a popular one that assumes it to be a quadratic equation in this speed. It has linear coefficient, $C_L$ and one quadratic coefficient $C_Q$. The selection of these coefficients is a trade-off. Too much artificial viscosity spreads the shock front over many cells. Reducing it sharpens the front but can leave oscillations behind the shock. How should we choose the two coefficients to reproduce the density on both sides?

For a flow with a known solution, we can run the simulation, measure the final density error, and adjust the coefficients to reduce it. Automatic differentiation (AD) applies the chain rule through the steps of the calculation to determine how that error changes with each coefficient~\cite{baydin}. Some operations have no derivative at particular inputs. For example, the viscosity calculation uses the absolute value of the velocity difference between the edges of a cell. Its slope changes from $-1$ to $1$ as that difference passes through zero. The solver also makes a choice about where to apply viscosity. It adds pressure in compressing cells and turns it off in expanding cells. We can apply AD to the calculation as written or use smooth approximations, as Korner et al.~\cite{korner} do for viscosity. Smoothing changes the pressure near the onset of compression. If we use the smoother rule to choose the coefficients, how well will those values work when we put them back into the original solver?

We answer this question for two flows. The first contains a single moving shock~\cite{albright}. The second, the Sod shock tube~\cite{sod}, also contains an expanding region and a second density jump where the gases meet. We start the searches with the same two coefficient values and evaluate the final density over the entire domain. We compare one FD and four AD strategies: the original, non-smooth simulation, a smooth version from exiting work~\cite{korner}, our own smooth version that is designed to be very close to the original simulation, and a method that freezes the non-smooth backwards gradients. Smoothness has been prioritized in related work~\cite{korner}, probably motivated by the fact that a Lipschitz-continuous gradient enables standard gradient-descent convergence guarantees and stable step-size selection~\cite{nesterov2004introductory,bottou2018optimization}. However, our results show that, for this solver, preserving fidelity to the original non-smooth dynamics is more important than smoothing the objective. We found that differentiating the original solver gives the smallest error on both flows. This result was initially surprising, but it is not unprecedented: successful ML models routinely use non-smooth operations such as ReLU activations, which can support effective gradient-based optimization despite their non-differentiability at zero~\cite{nair2010rectified,glorot2011deep}. We view this as an initial, encouraging result rather than a general prescription for AD in hydrodynamics. We hope that it motivates further studies across flow problems, parameters, and optimization criteria.

\section{Related work}

\paragraph{Choosing a measure of shock accuracy.}
Von Neumann and Richtmyer~\cite{vnr} introduced artificial viscosity to represent a shock on a mesh. Albright and Shashkov~\cite{albright} use isolated shocks to choose viscosity coefficients and use the local density to adjust the viscosity to the strength of a shock. Their comparisons include the fixed DYNA/ABAQUS coefficients that we use as a reference. Gyrya et al.~\cite{gyrya} use simulations from the FLAG hydrodynamics code~\cite{burton1992flag} to build a statistical model that predicts density error for a given choice of coefficients. They use Gaussian regression~\cite{rasmussen2006gaussian} for this prediction and measure the error in a window around the shock. Shashkov~\cite{shashkov} aligns velocity profiles from several times at the shock position to measure the width of a piston-driven shock and the oscillations behind it. We use the final density over the whole domain so that our comparison also includes errors away from the shock, including at the boundary between the two gases in the Sod problem and to avoid the introduction of additional non-smooth operations.

\paragraph{Differentiating the viscosity law.}
The compression speed has a simple change in slope. It increases with the speed at which the edges of a cell approach one another and stays zero as they move apart. The same function, $z\mapsto\max(0,z)$, is called a rectified linear unit in machine learning~\cite{goodfellow,glorot}. Gradient-based training has succeeded with this function~\cite{krizhevsky,he,kipf,vaswani} and with smooth alternatives~\cite{swish}. In flow calculations, Huang et al.~\cite{huang} differentiate through piecewise-linear rules that limit numerical fluxes for Sod. Korner et al.~\cite{korner} smooth both the onset of compression and the magnitude of the velocity difference in a Lagrangian solver. Related work has shown success on smoothed and on non-differentiable AD strategies for hydrodynamics but no direct comparison. In our problem we can test how each choice changes the predicted density.

\paragraph{Which dependencies enter the gradient?}
When a shock moves, the change in its position contributes to the change in the solution~\cite{herty}. Even with a known exact shock position, moving a cell edge changes how much gas from either side of the shock lies inside that cell. The timesteps can also change when we vary the coefficients. Korner et al.~\cite[slide~9]{kornertalk} call for including this dependence when computing derivatives. Alexe and Sandu~\cite{alexe} show that for some adaptive ordinary differential equation solvers, differentiating the timesteps can introduce terms that disagree with the sensitivity calculated from the continuous equations. We measure error in the numerical solution itself. We compare accounting for changes in timestep with keeping the recorded timesteps fixed when calculating the derivative, as in Zhuang et al.~\cite[Algorithm~2]{zhuang}. Amoignon~\cite[Appendix~B]{amoignon} holds artificial-dissipation coefficients fixed when approximating derivatives for an Euler solver. This motivates our test of holding selected quantities in the viscosity calculation fixed.

\section{Two flows with known density}\label{sec:solver}
\begin{figure}[!htbp]
\centering
\includegraphics[width=.94\linewidth,height=.53\textheight,keepaspectratio]{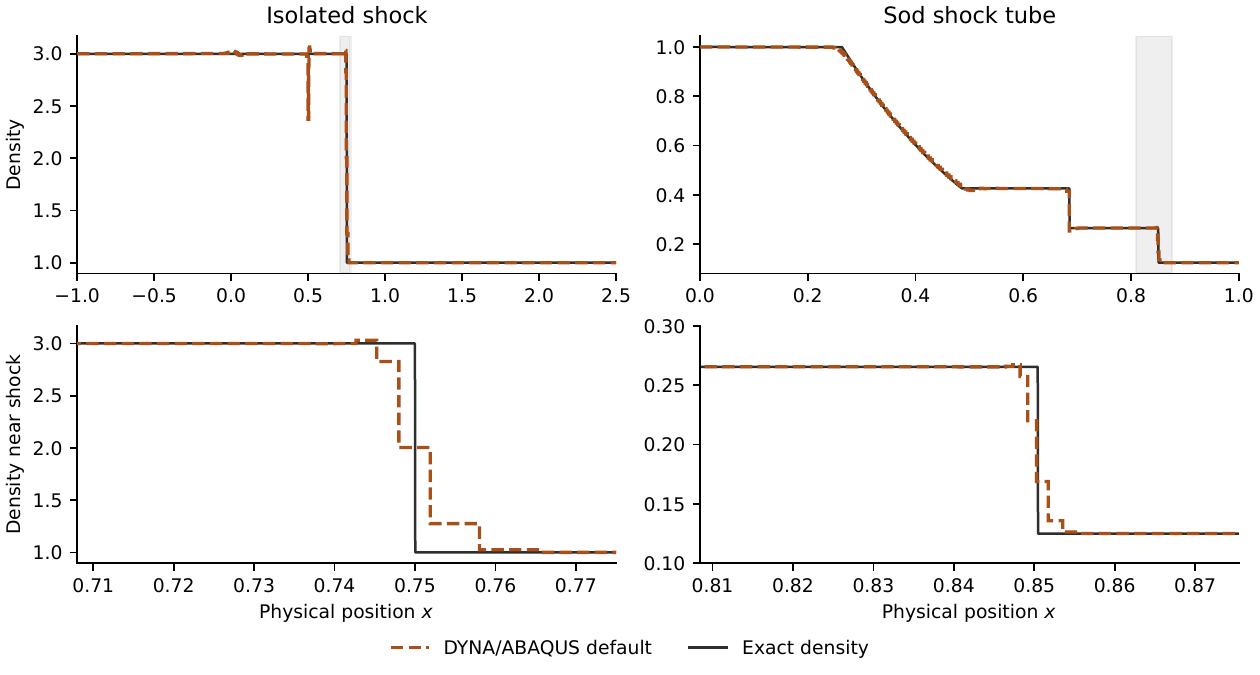}
\caption{Density across the isolated shock at $T=0.5$ (left) and the Sod tube at $T=0.2$ (right). The dashed curves use the DYNA/ABAQUS coefficients $(C_L,C_Q)=(0.06,1.5)$ and the solid curves give the exact solution. The enlargements of the shaded intervals show how far the default viscosity spreads each shock.}
\label{fig:dyna}
\end{figure}

We use two popular flows that have analytical ground truth solutions~\cite{albright}. The full profiles in Fig.~\ref{fig:dyna} illustrate the difficulty of judging a shock by eye. The default coefficients place both fronts close to their exact positions on the scale of the domain. In the enlargements we can see several intermediate cell densities where the exact solution jumps. 

\paragraph{Isolated shock.}
The gas on the right moves left into a shock travelling to the right. We place the initial interface at $x=0.5$ on $[-1,3]$. We give the density $\rho$, velocity $u$ and pressure $p$ in that order. The left and right states are $(3,0,1.65)$ and $(1,-1,0.15)$, respectively, with ratio of specific heats $\gamma=5/3$. The shock travels at speed $0.5$. At the comparison time $T=0.5$, its front lies at $x=0.75$ and separates density plateaus of 3 and 1.

\paragraph{Sod shock tube.}
Both gases start at rest on $[0,1]$. A diaphragm at $x=0.5$ separates the left state $(1,0,1)$ from the right state $(0.125,0,0.1)$, with $\gamma=7/5$. Removing it sends a shock to the right and a wave of expansion, or rarefaction, to the left. Between them lies the contact discontinuity, the boundary where the two gases share the same pressure and velocity but differ in density. At $T=0.2$ all three waves contribute to our comparison with the exact density.

\subsection{Forward simulation on a moving mesh}
We follow the simulations scheme of Albright and Shashkov~\cite{albright}. Each cell carries a fixed mass $m_i$. Its density $\rho_i=m_i/h_i$ changes as the distance $h_i=x_{i+1}-x_i$ between its nodes changes. The nodal velocities $u_j$ determine whether the cell is compressing. For a velocity difference $d_i=u_{i+1}-u_i$, the compression speed is $s_i=\max(0,-d_i)$. The artificial viscosity adds $q_i$ to the ideal-gas pressure $p_i$. With specific internal energy $e_i$ and sound speed $c_i$, the original solver uses
\begin{equation}
 p_i=(\gamma-1)\rho_i e_i,\qquad c_i=\sqrt{\gamma(\gamma-1)e_i},\qquad
 q_i=\rho_i s_i(C_Lc_i+C_Qs_i).
 \label{eq:pressure}
\end{equation}
Both coefficients are dimensionless. The linear term dominates when $C_Lc_i>C_Qs_i$, while the quadratic term gains weight as the compression strengthens. The resulting pressure difference across a node changes its velocity, and the work $-q_i d_i$ heats a compressing cell. Thus a change in either coefficient affects the next cell width, density and gas pressure.

We start with 512 equal cells and a node at the interface. The interface node takes the density-weighted mean of the two initial velocities, $-0.25$ for the isolated shock and zero for Sod. The boundary nodes keep their initial velocities. The Courant factor $\nu=0.5$ limits each timestep to half the time for sound to cross a cell and half the time for two approaching nodes to meet at their current speeds~\cite{courant1928}. The timestep is
\begin{equation}
 \dt_n=\min\left\{\min_i\frac{\nu h_i}{c_i},\
            \min_{i:s_i>0}\frac{\nu h_i}{s_i},\ 1.2\dt_{n-1}\right\}.
 \label{eq:dt}
\end{equation}
The last bound limits step growth from the second step onward. The remaining-time bound brings every run to the prescribed final time $T$. We floor the acoustic denominator at $10^{-30}$ and include the closing-speed constraint only above that speed.

\paragraph{One step on the moving mesh.}
Within each timestep the predictor and corrector use the same update with different pressures. For a cell pressure field $P$, the difference in total pressure on either side of node $j$ accelerates its mass $M_j=(m_{j-1}+m_j)/2$. Its trial velocity $U_j(P)$ and step-averaged velocity $V_j(P)$ determine the trial position $X_j(P)$, density $R_i(P)$ and energy $E_i(P)$ according to
\begin{align}
 U_j(P)&=u_j^n-\frac{\dt}{M_j}(P_j-P_{j-1}),&
 V_j(P)&=\tfrac12\bigl(u_j^n+U_j(P)\bigr),\nonumber\\
 X_j(P)&=x_j^n+\dt V_j(P),&
 R_i(P)&=\frac{m_i}{X_{i+1}(P)-X_i(P)},\nonumber\\
 E_i(P)&=e_i^n-\frac{\dt}{m_i}P_i\bigl[V_{i+1}(P)-V_i(P)\bigr].
 \label{eq:stage}
\end{align}
We impose the boundary velocities before computing $V$. Starting from the old state, the predictor uses $P^{\rm pr}=p^n+q^n$, which gives $p_i^*=(\gamma-1)R_i(P^{\rm pr})E_i(P^{\rm pr})$. The corrector applies the same update to the old state with $P^{\rm co}=p^*+q^n$. Its $X,U,R,E$ give the new position, velocity, density and energy. Both stages use the old viscous pressure. Its contribution to the predicted gas pressure also enters the corrector.

\subsection{Comparing density on the moving mesh}
A cell that straddles the exact shock contains gas from both plateaus. Taking the density at its center would assign the entire cell to one side of the jump. We instead compute the exact mass between its edges and divide by its width. If $A(x,T)$ is an antiderivative of the exact density with respect to position, the exact cell average $b_i$ and the integrated squared error for viscosity coefficients $(C_L,C_Q)$ are
\begin{equation}
 b_i=\frac{A(x_{i+1},T)-A(x_i,T)}{h_i},\qquad
 \orig(C_L,C_Q)=\sum_i h_i(\rho_i-b_i)^2.
 \label{eq:score}
\end{equation}
For a shock at $x_s$ separating densities $\rho_\ell$ and $\rho_r$, we use 
\begin{equation}
 A(x,T)=\rho_\ell x+(\rho_r-\rho_\ell)\max(0,x-x_s).
 \label{eq:shock-mass-integral}
\end{equation}
For Sod we also integrate the continuous rarefaction analytically and include a jump at the contact.

Changing a viscosity coefficient moves the cell edges even though the exact density $\rho^*(x,T)$ stays the same. For example, a cell acquires mass at density $\rho^*(x_{i+1},T)$ as its right edge moves to the right. Differentiating its exact average gives
\begin{equation}
 h_i\,\delta b_i=\rho^*(x_{i+1},T)\,\delta x_{i+1}
                 -\rho^*(x_i,T)\,\delta x_i-b_i\,\delta h_i ,
 \label{eq:targetvariation}
\end{equation}
whenever neither edge lies on a jump. The gradient of the density error therefore includes the motion of the reference cell as well as the change in the numerical density.

\section{Five ways to differentiate the calculation}\label{sec:treatments}
A change in $C_L$ or $C_Q$ can change which cells compress, which cell limits the timestep, and which cell contains the exact front. We compare five ways of computing derivatives, one finite difference (FD) method and four automatic differentiation methods. FD and the first two AD methods run the original solver. One differentiates every operation along the computed solution (direct AD). The other holds selected quantities fixed while computing derivatives (frozen-output AD). At the same coefficients these two methods give identical densities. The other two methods smooth parts of the solver and can change the density itself. We write $\score$ for the density error in the solver a search uses to choose coefficients. We write $\orig$ for the error when we run the original solver with those same coefficients.

For each flow and method we choose one value of $C_L$ and one of $C_Q$ for all cells and timesteps. Each primary search starts at $(0.5,0.5)$ and can accept up to 100 updates. These searches use the same mesh and Courant factor. All simulations run in double precision. To compare the selected coefficients, we run an independent implementation of the original solver with each choice and measure the error using Eq.~\eqref{eq:score}.

Let $C^{(k)}=(C_L^{(k)},C_Q^{(k)})$ be the viscosity coefficients
at iteration $k$. We use the full gradient estimate $g^{(k)}$ and try
\begin{equation}
  C_{\mathrm{trial}}
  = C^{(k)} - \alpha_j \frac{g^{(k)}}{\lVert g^{(k)}\rVert_2},
  \qquad
  \alpha_j = 0.1\,2^{-j}, \quad j=0,\ldots,24.
\end{equation}
We set $C^{(k+1)}=C_{\mathrm{trial}}$ for the
first trial that satisfies $\score(C_{\mathrm{trial}})<\score(C^{(k)})$. This backtracking line search starts with $\alpha_0=0.1$, halves the step length after each rejected trial, and stops the optimization if none of the 25 trials lowers $\score$.

\subsection{Finite differences on the original solver}
With two coefficients, we can also estimate the derivatives by rerunning the original solver at nearby coefficient values. For this search we displace one coefficient $C\in\{C_L,C_Q\}$ at a time by $h_L=0.06$ or $h_Q=0.08$. With $e_j$ the coordinate vector and $h_j^+,h_j^-$ the available distances, we take
\begin{equation}
 g_j^{\rm FD}=\frac{J(C+h_j^+e_j)-J(C-h_j^-e_j)}{h_j^++h_j^-}.
 \label{eq:secant}
\end{equation}
Each run chooses its own timesteps. We estimate the slope from the errors on either side of the current coefficient value. At a bound, we use the error at the bound and one value inside the allowed range. The original solver gives the same density whether we differentiate or hold selected quantities fixed, so the same finite-difference (FD) search provides a comparison for both methods.

As a consistency check, we compared AD gradients with the centered finite-difference estimates using perturbations of $5\times10^{-6}$. The relative differences were below $1.5\times10^{-7}$, showing that the two gradient calculations agree to about seven significant digits.

\subsection{Automatic Differentiation of the original solver}
We work backward from the final density error, applying the chain rule to each operation the solver executed. This is reverse-mode AD. In compression, changes in both nodal velocities enter $q_i$ through $s_i=-d_i$. In expansion, $q_i$ stays zero. At $d_i=0$ the implementation takes the $d_i\leq 0$ branch and assigns zero derivative to the absolute value at the origin. A similar choice occurs in time. When cell $k$ alone supplies the acoustic bound in Eq.~\eqref{eq:dt}, a change in its width or sound speed gives
\begin{equation}
 \delta\dt_n=\nu\left(\frac{\delta h_k}{c_k}-\frac{h_k\,\delta c_k}{c_k^2}\right).
\end{equation}
When the remaining time sets the last step, $\delta\dt_n=-\delta t_n$. We follow these changes through the trajectory and include the moving target in Eq.~\eqref{eq:targetvariation}. Wherever the operations are differentiable and the active choices and step count persist locally, this gives the derivative of the discrete error. At a tie the result depends on the convention of the executed operation.

\subsection{Frozen backward gradients}
We vary two parameters, the linear viscosity coefficient $C_L$ and the quadratic viscosity coefficient $C_Q$. The initial mesh and fluid state, masses, boundary velocities, ratio of specific heats, Courant factor, step growth limit and final time are prescribed for each test. For each trial pair, we run the original simulation. When differentiating the final density error, we hold four computed quantities at their values from that run. They are the compression speed $s_i$ and sound speed $c_i$ in the viscosity law, each accepted timestep $\dt_n$, and the exact average density $b_i$ in each final cell. We choose the same four calculations that we smooth in Section~\ref{sec:compact} so that we can compare omitting their derivatives with differentiating their smooth approximations.

The viscous pressure $q_i=\rho_i s_i(C_Lc_i+C_Qs_i)$ in Eq.~\eqref{eq:pressure} has five inputs. Besides the two coefficients and the two speeds, it depends on the computed cell density $\rho_i$. Let $\delta$ denote the first-order change when we vary one coefficient with the other held fixed. In the original simulation, the density and both speeds can respond to this change. The product rule gives
\begin{equation}
 \begin{aligned}
 \delta q_i={}&\rho_i s_i(c_i\,\delta C_L+s_i\,\delta C_Q)
                +s_i(C_Lc_i+C_Qs_i)\,\delta\rho_i\\
              &+\rho_i(C_Lc_i+2C_Qs_i)\,\delta s_i
                +\rho_i s_i C_L\,\delta c_i .
 \end{aligned}
 \label{eq:pressure-change}
\end{equation}
We hold the two speeds fixed to measure how a change in viscosity acts at the compression and sound speeds observed in that cell at that step. Setting $\delta s_i=\delta c_i=0$ in Eq.~\eqref{eq:pressure-change} removes its second line and gives
\begin{equation}
 \delta q_i=\rho_i s_i(c_i\,\delta C_L+s_i\,\delta C_Q)
            +s_i(C_Lc_i+C_Qs_i)\,\delta\rho_i .
 \label{eq:pressure-change-fixed}
\end{equation}
The first term in Eq.~\eqref{eq:pressure-change-fixed} gives the direct effect of changing either coefficient. We keep the second term because pressure differences at earlier steps change the nodal velocities and move the cell edges. The resulting change in width $h_i$ changes the density $\rho_i=m_i/h_i$. We also retain the change in internal energy due to pressure work and the resulting change in gas pressure in Eq.~\eqref{eq:stage}.

The other two quantities enter when we advance the fluid and when we measure its error. We hold $\dt_n$ fixed in Eq.~\eqref{eq:stage} so that the pressure acts for the same length of time. When a cell straddles the exact shock, moving an edge changes how much gas from one side lies inside the cell. We hold $b_i$ fixed in Eq.~\eqref{eq:score} so that we compare the changing computed density with the same reference value. The cell width that weights this error still varies. We use the resulting derivative to choose a search direction and recompute all four quantities for each new trial pair.

\subsection{Our regularized simulation}\label{sec:compact}
The fourth model is labeled Regularized in the figures and tables. We smooth all non-smooth operations of the original solver, i.e., the onset of compression, the sound speed near zero energy, the size of the timesteps, and the exact mass integral near a shock or contact. 

\begin{figure}[htbp]
\centering
\includegraphics[width=\linewidth]{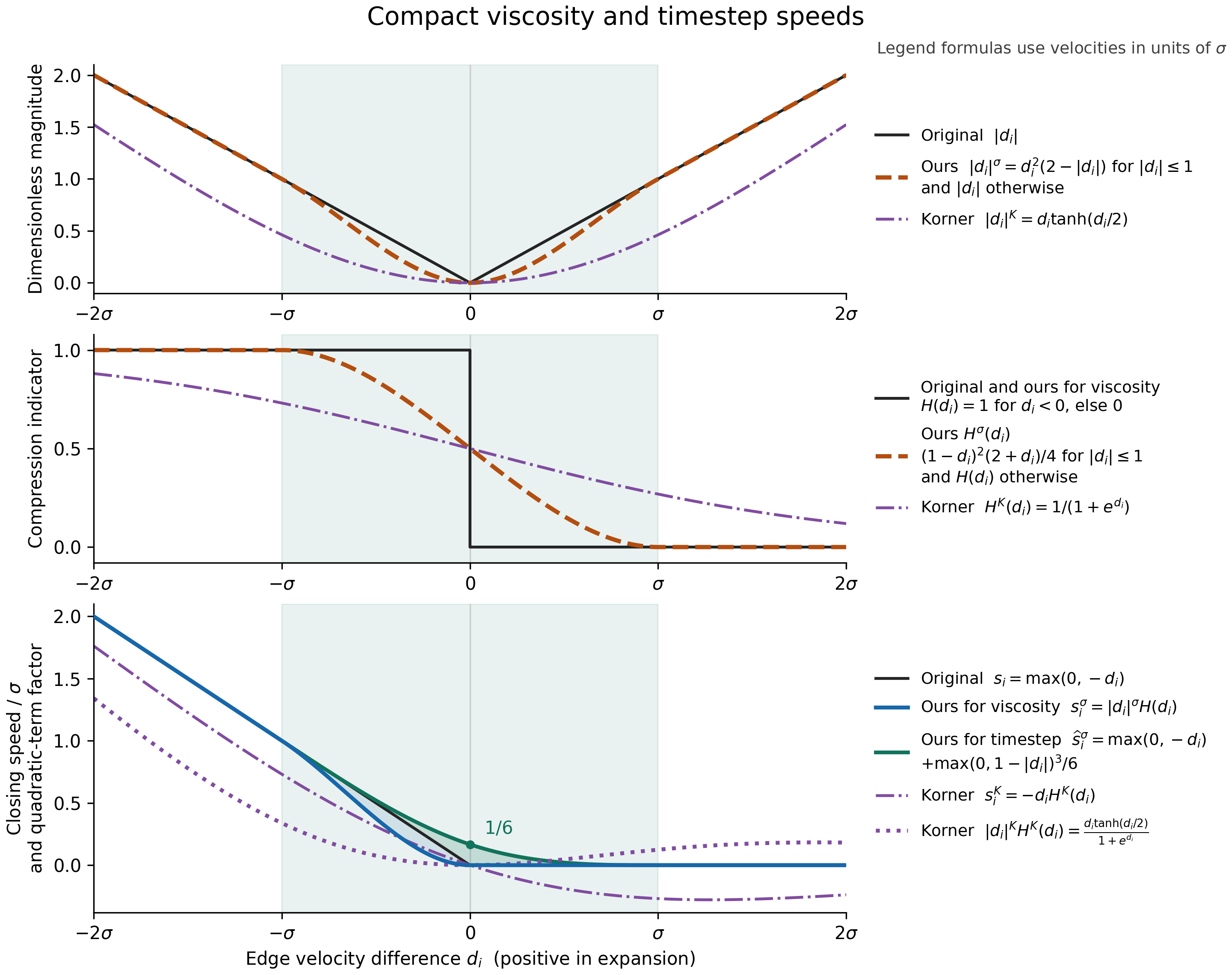}
\caption{Our smooth regularizations in comparison with the original non-smooth functions and Korner's (Section~\ref{sec:korner}). We use cubic functions that change the original functions only within the green range $[-\sigma,\sigma]$. Top: magnitude, middle: indicator, bottom closing speed. Closing speed is used for viscosity and for timestep. Since each case comes with different requirements, we need two versions. For viscosity (blue $s_i^\sigma$), it must be strictly zero for positive inputs. For timestep (green $\hat s_i^\sigma$), it must be larger than the original closing speed. 
The legend formulas measure velocities in units of each method's smoothing width $\sigma$.}
\label{fig:korner-factors}
\end{figure}

\paragraph{Compression speed for viscosity.}
We want to smooth the onset of artificial viscosity while keeping the simulated shock close to the one produced by the original solver. Figure~\ref{fig:korner-factors} shows that the difficulty arises where the velocity difference $d_i=u_{i+1}-u_i$ passes through zero. The original compression speed (bottom),
\begin{equation}
 s_i=|d_i|H(d_i)=-d_iH(d_i)=\max(0,-d_i)
 \label{eq:original-closing-speed}
\end{equation}
is the product of the magnitude $|d_i|$ (top) and the indicator function $H(d_i)$ (middle), which are both not smooth at zero.
In the viscous pressure in Eq.~\eqref{eq:pressure} we want a rounded speed that still vanishes in expansion so that just like the original artificial viscosity, it introduces no artificial heating or cooling during expansion. 

We round the magnitude near zero (orange, top) using a cubic function that does only change the behavior inside the adjustable interval $[-\sigma,\sigma]$.
\begin{align}
 |d_i| &\longrightarrow |d_i|^\sigma =
 \begin{cases}
 \dfrac{d_i^2}{\sigma}\!\left(2-\dfrac{|d_i|}{\sigma}\right),
       & |d_i|<\sigma,\\[3pt]
 |d_i|, & |d_i|\geq\sigma,
 \end{cases}
 \label{eq:compact_magnitude}
\end{align}
We choose a narrow width relative to the velocity differences across the $N$ cells. In simulation units we set
\begin{equation}
 \sigma=\epsilon S(d),\qquad
 S(v)=\sqrt{1+\frac{1}{N}\sum_{j=1}^{N}v_j^2},\qquad \epsilon=10^{-6}.
 \label{eq:velocity-width}
\end{equation}
The constant keeps the width positive at rest. When we differentiate, we include the dependence of $\sigma$ on the velocities.

This adaptation is already enough to get a smooth closing speed and retain its compression side even when paired with the original indicator (black, middle). This gives the blue speed in the bottom panel,
\begin{align}
 s_i &\longrightarrow s_i^\sigma=|d_i|^\sigma H(d_i).
 \label{eq:compact}
\end{align}

\paragraph{Closing speed for the timestep.}
In the timestep bound in Eq.~\eqref{eq:dt} we need a speed large enough to limit how far the edges can travel. 
If we would choose a regularizer that falls below the original closing speed, we would violate the CFL limit~\eqref{eq:dt}.
We therefore use the upper estimate 
\begin{equation}
 \widehat{s}_i^\sigma(d_i)=\max(0,-d_i)
       +\frac{\max(0,\sigma-\lvert d_i\rvert)^3}{6\sigma^2}.
 \label{eq:cubic-closing-speed}
\end{equation}
Its cubic correction lifts the green curve above $s_i$ only inside the compact interval $[-\sigma,\sigma]$. Outside the interval it, too, agrees with $s_i$.

\paragraph{Choosing the timestep.}
Even when both speeds vary smoothly, a small change in velocity can change which cell limits the next step. At a tie the two bounds in Eq.~\eqref{eq:dt} can have different slopes. We combine their reciprocals by summing their $p$th powers and taking the $p$th root. This gives a smooth maximum at least as large as every reciprocal, so inverting it gives a step that satisfies every bound. In logarithmic coordinates this is the log-sum-exp soft maximum (softmax)~\cite[Sec.~3.1.5]{boyd2004convex}, which gives
\begin{equation}
 \dt_n=
 \left[\sum_i\left(\frac{c_i^\epsilon}{\nu h_i}\right)^p
      +\sum_i\left(\frac{\widehat{s}_i^\sigma}{\nu h_i}\right)^p
      +\left(\frac{1}{1.2\dt_{n-1}}\right)^p\right]^{-1/p}.
 \label{eq:smoothstep}
\end{equation}
Increasing $p$ brings the step closer to the smallest input bound. With 512 cells and a growth bound, the step can fall below that minimum by at most 10.3\% at $p=64$ and 2.7\% at $p=256$. We use $p=256$ in the main comparison and test the effect of this choice in Section~\ref{sec:whichchange}.

\paragraph{Sound speed in the pressure and timestep.}
A second difficulty occurs in cold gas. In Eq.~\eqref{eq:pressure} the sound speed approaches zero with the internal energy, but its slope grows without bound. Following Korner et al.~\cite[slide~22]{kornertalk}, we add a positive offset under the square root. We scale our offset with the cell energies using Eq.~\eqref{eq:velocity-width},
\begin{equation}
 c_i=\sqrt{\gamma(\gamma-1)e_i}\quad\longrightarrow\quad
 c_i^\epsilon=\sqrt{\gamma(\gamma-1)e_i+\epsilon^2 S(e)}.
 \label{eq:smooth-sound-speed}
\end{equation}
The offset gives cold gas a small positive sound speed with a finite slope at zero energy. We use $c_i^\epsilon$ for the acoustic timestep bound and in the viscous pressure. The gas pressure uses the stored energy $e_i$. With both speed replacements, the viscous pressure in Eq.~\eqref{eq:pressure} becomes
\begin{equation}
 \rho_i s_i(C_Lc_i+C_Qs_i)
 \quad\longrightarrow\quad
 \rho_i s_i^\sigma(C_Lc_i^\epsilon+C_Qs_i^\sigma).
 \label{eq:compact-pressure}
\end{equation}

\paragraph{Comparing densities on the final mesh.}
To compare densities in Eq.~\eqref{eq:score}, we divide the exact mass
between the two edges of each cell by its width. Changing a viscosity
coefficient can move an edge across the exact shock. Consider the right
edge of a cell moving to the right. Before it crosses the shock, the gas
it adds to the cell has the density on the left. After it crosses, the
added gas has the density on the right. The cell mass changes continuously,
but its slope with respect to the edge position changes abruptly.

In Eq.~\eqref{eq:shock-mass-integral}, the indicator $H(x_s-x)$ is zero
to the left of the shock and one to its right. Integrating this indicator
up to the edge at $x$ gives the distance that the edge extends past the
shock. For the coefficient search, we replace $H$ inside the integral
by our smooth step $H^\sigma$, shown in orange in the middle panel of
Fig.~\ref{fig:korner-factors},
\begin{equation}
 \begin{aligned}
 (x-x_s)\,H(x_s-x)
   &= \int_{-\infty}^{x} H(x_s-\xi)\,d\xi \\
   &\longrightarrow \int_{-\infty}^{x} H^\sigma(x_s-\xi)\,d\xi,
   \qquad \sigma=\epsilon(x_N-x_0).
 \end{aligned}
 \label{eq:hinge}
\end{equation}
Here $\sigma$ is a distance. As the edge moves from $x_s-\sigma$ to
$x_s+\sigma$, the argument $x_s-x$ decreases, so the weight of the
right-hand density rises smoothly from zero to one.

We use this replacement at the isolated shock and at the shock and
contact in Sod. The density is continuous through the rarefaction, so
we keep its exact integral. After choosing the coefficients, we evaluate
them in the original solver using the exact cell averages in
Eq.~\eqref{eq:score}.

\subsection{Korner's viscosity in our one-dimensional solver}\label{sec:korner}
For comparison, we also implement a regularized solver that follwos the suggestions by Korner et al.~\cite{korner}.

\paragraph{Magnitude and compression indicator.}
The purple curves in the top two panels of Fig.~\ref{fig:korner-factors} show the two replacements. Korner et al.\ use one fifth of the wave speed in each cell as the width of both transitions~\cite[Sec.~3.2]{korner}. Their materials use a Mie--Gr\"uneisen equation of state~\cite[Sec.~3.1]{korner}. For our ideal gas we use the smoothed sound speed $c_i^\epsilon$ from Eq.~\eqref{eq:smooth-sound-speed}, so their width becomes $\sigma=0.2c_i^\epsilon$. With this width, their replacements in our notation are
\begin{align}
 |d_i| &\longrightarrow |d_i|^K
       =\frac{d_i}{\sigma}\tanh\!\left(\frac{d_i}{2\sigma}\right),
       \label{eq:korner-magnitude}\\
 H(d_i)&\longrightarrow H^K(d_i)=\frac{1}{1+\exp(d_i/\sigma)} .
       \label{eq:korner-indicator}
\end{align}
The published magnitude is dimensionless because its argument is the velocity difference divided by the wave-speed scale. We retain this expression and the factor $0.75$ as printed. The figure uses one smoothing width as the velocity unit for each method. The orange and purple curves can therefore be compared by shape, even though our viscosity uses the much narrower width in Eq.~\eqref{eq:velocity-width} for these flows.

\paragraph{Viscous pressure in expansion.}
We start with their stress before smoothing and write it in our variables. For a velocity that varies linearly between two nodes, the velocity gradient is $d_i/h_i$. Multiplying by the cell width gives the velocity difference $d_i$ that we use in Eq.~\eqref{eq:pressure}. Korner et al.\ add the viscous stress to the negative gas pressure, so we take the negative of their stress to obtain our added pressure. Their unsmoothed law then gives
\begin{equation}
 \text{Korner's viscous pressure before smoothing}
 = 0.75\,
   \underbrace{\rho_i\bigl[-d_i H(d_i)\bigr]
   \bigl(C_L c_i+C_Q|d_i|\bigr)}_{\text{our original }q_i}.
 \label{eq:korner-before}
\end{equation}
Here $H(d_i)$ determines whether viscosity acts at all, and $|d_i|$ sets the strength of the quadratic term. In compression both $-d_i$ and $|d_i|$ equal our closing speed $s_i$. In expansion the indicator is zero. This recovers the original pressure in Eq.~\eqref{eq:pressure}, multiplied by the factor $0.75$ in their stress.

Korner's smoothed indicator from the middle panel of Fig.~\ref{fig:korner-factors} gives their signed closing speed, the dash-dotted purple curve in the bottom panel,
\begin{align}
 s_i=-d_iH(d_i)&\quad\longrightarrow\quad s_i^K=-d_iH^K(d_i),
       \label{eq:korner-compression}
\end{align}
The dotted purple curve shows their magnitude factor in the quadratic term,
\begin{align}
 |d_i| H(d_i)&\quad\longrightarrow\quad |d_i|^K H^K(d_i),
       \label{eq:korner-quadratic}
\end{align}
the product of the two purple curves above it.
Please note that in the original law, the signed closing speed $-d_iH(d_i)$ and the magnitude factor in the quadratic term $|d_i|H(d_i)$ agree because
the indicator vanishes in expansion but after smoothing, the distinction
matters. In expansion, $s_i^K=-d_iH^K(d_i)$ becomes negative, while
$|d_i|^K H^K(d_i)$ stays nonnegative.

Substituting $H^K(d_i)$ for $H(d_i)$ and $|d_i|^K$ for $|d_i|$
in Eq.~\eqref{eq:korner-before}, and using the smoothed sound speed
$c_i^\epsilon$, gives Korner's artificial viscosity
\begin{equation}
 q_i^K=0.75\,\rho_i s_i^K\bigl(C_L c_i^\epsilon+C_Q|d_i|^K\bigr).
 \label{eq:korner}
\end{equation}

When the edges move apart, $d_i>0$ and the signed speed $s_i^K$ is
negative. With positive viscosity coefficients, the viscous pressure
$q_i^K$ is then negative as well. Its work $-q_i^K d_i$ at those
velocities adds heat to the expanding gas. Our viscosity vanishes there.
The expanding gas in the Sod tube lets us test how much this difference
affects the density.

\paragraph{Timesteps and density comparison.}
In our one-dimensional solver we follow the viscosity law of Korner et al.~\cite[Sec.~3.2]{korner} as closely as possible. For our two flows, they do not specify how to choose the size of each timestep or how to compare the computed and exact densities on the final mesh~\cite[Secs.~3.3 and~4.2]{korner}. We therefore choose each timestep with our smooth rule in Eq.~\eqref{eq:smoothstep} and average the reference density over each cell using our smooth approximation in Eq.~\eqref{eq:hinge}.

\section{Density accuracy in the original solver}\label{sec:comparison}
We want coefficients that improve the density in the solver we intend to use. For each search we therefore ask two questions. How closely does its final density agree with the exact solution? How closely does the original solver agree when we give it the same coefficients? Tables~\ref{tab:shock} and~\ref{tab:sod} give the first error as $\score$ and the second as $\orig$. They coincide for searches that run the original simulation, including the one that freezes quantities only when computing the gradient.

We compare against the DYNA/ABAQUS defaults $(C_L,C_Q)=(0.06,1.5)$ reported by Albright and Shashkov~\cite[Eq.~(46)]{albright}. For the isolated shock we also test $(0.576,0.234)$, the values Gyrya et al.~\cite[Table~1]{gyrya} selected for the same flow. Please note that Gyrya et al.\ chose these coefficients using the density error near the
shock. We evaluate the error over the entire domain.

\begin{figure}[!htbp]
\centering
\includegraphics[width=.96\linewidth,height=.55\textheight,keepaspectratio]{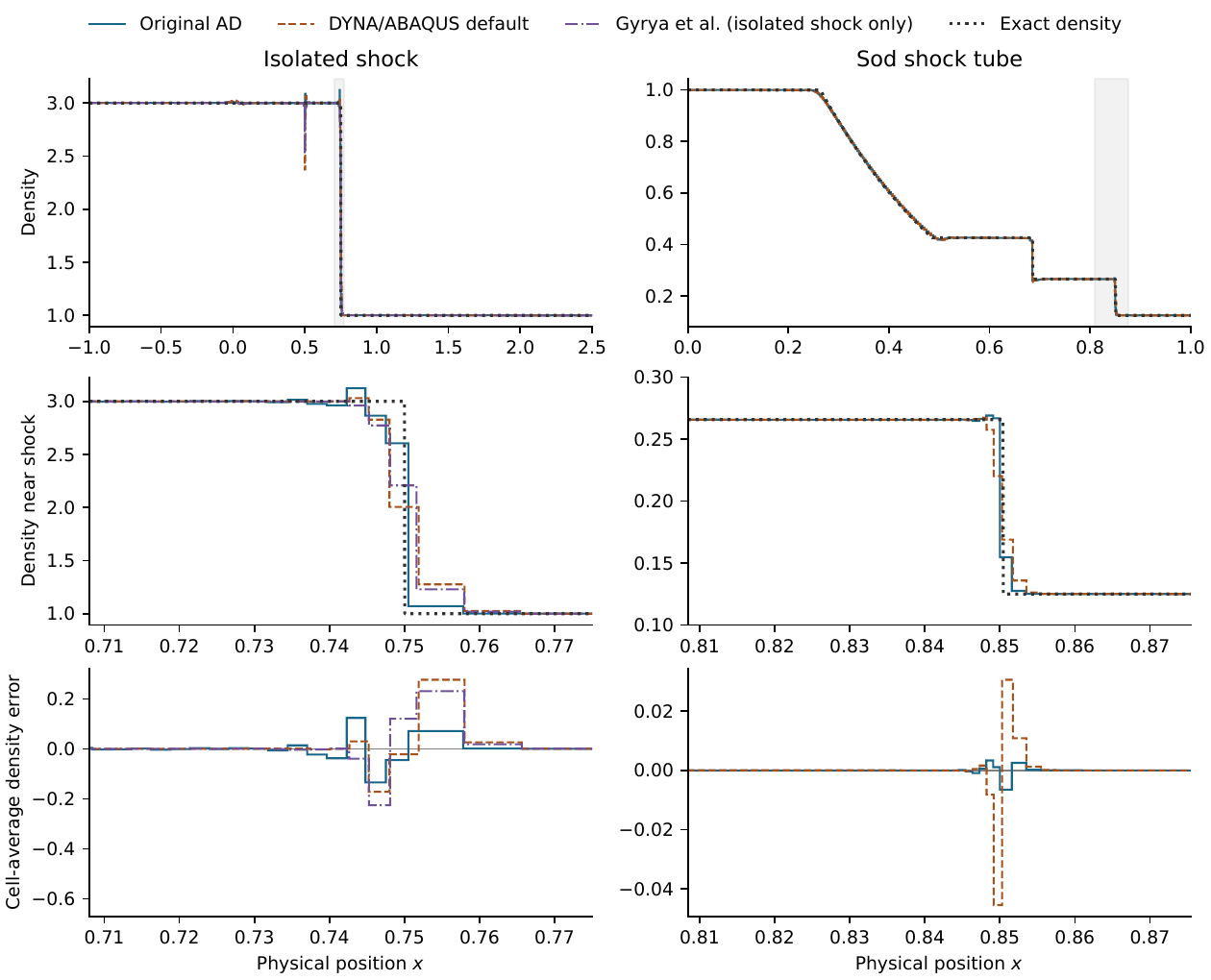}
\caption{Final density in the original solver with published coefficients and with the coefficients chosen by direct AD. The middle panels enlarge the shock fronts. On the left the AD coefficients sharpen the jump and give a density above the exact plateau immediately behind it. On the right the numerical jump in Sod spans fewer cells with the AD coefficients than with the defaults. The bottom panels subtract the exact cell average from the computed density in the enlarged intervals.}
\label{fig:profiles}
\end{figure}

\paragraph{Isolated shock.}
With the DYNA/ABAQUS coefficients $(C_L,C_Q)=(0.06,1.5)$, the solver
spreads the sharp density jump over several cells. The left panels of Fig.~\ref{fig:profiles} show what changes when direct AD chooses the coefficients. The jump becomes sharper, but the density immediately behind (left to shock) it rises to $3.123$ where the exact value is $3$. The improvement at the front significantly outweighs this error behind it. Over the whole domain, direct AD reduces the error by $88.6\%$ relative to the defaults and by $82.6\%$ relative to the values from Gyrya et al. (Table~\ref{tab:shock}). 
The finite-difference search stops after eight updates, while direct AD reaches the 100-update limit with less linear viscosity, more quadratic viscosity, and a $4.5\%$ lower density error (Table~\ref{tab:shock}).

\begin{table}[htbp]
\centering
\small
\caption{Isolated shock on 512 cells. Each row gives the error during the search ($\score$) and in the original solver with the same coefficients ($\orig$), in units of $10^{-4}$. \% DYNA gives $\orig$ as a percentage of the default error. Our regularized solver has the smallest error during the search. Direct AD gives the smallest error in the original solver. All searches start at $(0.5,0.5)$. Both smooth searches use $p=256$. Stop gives the number of accepted updates and the reason the search ended. B denotes the 100-update limit, L an unsuccessful line search, G the gradient tolerance after accounting for the bounds, and F a failed starting simulation. Bold marks the lowest error in each column.}\label{tab:shock}
\medskip\setlength{\tabcolsep}{4pt}\renewcommand{\arraystretch}{1.18}
\begin{tabular}{llrrrrrrr}\hline
Coefficient choice & Search & $C_L$ & $C_Q$ & $\score$ & $\orig$ & \% DYNA & Stop & CPU s\\\hline
DYNA/ABAQUS default & --- & 0.060 & 1.500 & --- & 19.279287 & 100.00 & --- & --- \\
Gyrya et al. & --- & 0.576 & 0.234 & --- & 12.661228 & 65.67 & --- & --- \\
\hline Original solver & AD & 0.07302 & 0.12261 & 2.199925 & \textbf{2.199925} & 11.41 & 100/B & 173.6 \\
Original solver & FD & 0.12154 & 0.06886 & 2.303297 & 2.303297 & 11.95 & 8/L & 6.5 \\
Frozen outputs & AD & 0.01913 & 0.14933 & 2.351605 & 2.351605 & 12.20 & 7/L & 4.7 \\
Regularized & AD & 0.05629 & 0.11982 & \textbf{2.161158} & 2.242401 & 11.63 & 100/B & 236.2 \\
Korner viscosity & AD & --- & --- & --- & --- & --- & 0/F & --- \\
\hline
\end{tabular}
\par\smallskip\raggedright
\end{table}

Our regularized solver reaches an even smaller error during its search. Does it choose better coefficients? In Table~\ref{tab:shock} its error is $2.161\times10^{-4}$ during the search and $2.242\times10^{-4}$ when we put the same coefficients into the original solver. Direct AD gives $2.200\times10^{-4}$ there. There is no corresponding result for Korner viscosity from this start. 

With Korner viscosity at $(C_L,C_Q)=(0.5,0.5)$, the predictor gives
negative internal energy on the second timestep, before the search can
choose a direction. In the cell that fails, $s_i^K$ differs from the
original closing speed $s_i$ by less than $0.01\%$. The quadratic term
in Eq.~\eqref{eq:korner} uses the dimensionless magnitude $|d_i|^K=9.62$,
where the original law uses $|d_i|=1.11$ in our velocity units. The
resulting viscous pressure pushes the approaching cell edges apart.
The predictor holds the pressure fixed over the step, so the work done
as the cell expands exceeds its internal energy (Eq.~\eqref{eq:stage}).

We tested each factor separately. Restoring $s_i$ in place of $s_i^K$
still gives negative energy on step two. Changing the prefactor from
$0.75$ to $1$ gives negative energy on step one. Multiplying only
$|d_i|^K$ by its velocity scale $\sigma=0.2c_i^\epsilon$ lets the run
reach the final time at the same Courant factor of $0.5$. With the
published viscosity law, halving the Courant factor to $0.25$ also lets
the run finish.

\paragraph{Sod shock tube.}
Here the two searches on the original solver give almost the same answer, both direct AD and FD choose a linear coefficient near $0.0754$ and set the quadratic coefficient to zero. Their final errors differ by less than two parts per million, and both reduce the default error by about $31\%$ (Table~\ref{tab:sod}). The enlarged shock in the right column of Fig.~\ref{fig:profiles} shows the transition over fewer cells. Choosing the coefficients for this flow makes a much larger difference than the choice between these two gradients.

\begin{table}[htbp]
\centering
\small
\caption{Sod shock tube on 512 cells. The first row gives the density
error with the DYNA/ABAQUS defaults. Each subsequent row gives one
search from $(C_L,C_Q)=(0.5,0.5)$ and the linear and quadratic
coefficients it selects. At those coefficients, $\score$ is the final
density error in the solver used for the search, and $\orig$ is the
error when we run the original solver. Both errors are in units of
$10^{-5}$. Bold marks the smallest error in each column. The \% DYNA
column gives $\orig$ as a percentage of the default error. Stop gives
the number of accepted updates and the reason the search ended:
G means the gradient met the stopping tolerance, and L means the line
search found no further decrease. CPU s gives the single-thread CPU
time for the search in seconds. Both smooth searches use the timestep
exponent $p=256$.}\label{tab:sod}
\medskip\setlength{\tabcolsep}{4pt}\renewcommand{\arraystretch}{1.18}
\begin{tabular}{llrrrrrrr}\hline
Coefficient choice & Search & $C_L$ & $C_Q$ & $\score$ & $\orig$ & \% DYNA & Stop & CPU s\\\hline
DYNA/ABAQUS default & --- & 0.060 & 1.500 & --- & 1.612385 & 100.00 & --- & --- \\
\hline Original solver & AD & 0.07539 & 0.00000 & 1.117703 & \textbf{1.117703} & 69.32 & 23/G & 52.6 \\
Original solver & FD & 0.07550 & 0.00000 & 1.117705 & 1.117705 & 69.32 & 15/L & 15.8 \\
Frozen outputs & AD & 0.06406 & 0.07388 & 1.127081 & 1.127081 & 69.90 & 11/L & 9.1 \\
Regularized & AD & 0.07386 & 0.00000 & \textbf{1.109802} & 1.118419 & 69.36 & 26/G & 40.5 \\
Korner viscosity & AD & 0.00000 & 0.04158 & 1.161137 & 1.180400 & 73.21 & 16/G & 21.8 \\
\hline
\end{tabular}
\par\smallskip\raggedright
\end{table}

\begin{figure}[!htbp]
\centering
\includegraphics[width=.94\linewidth]{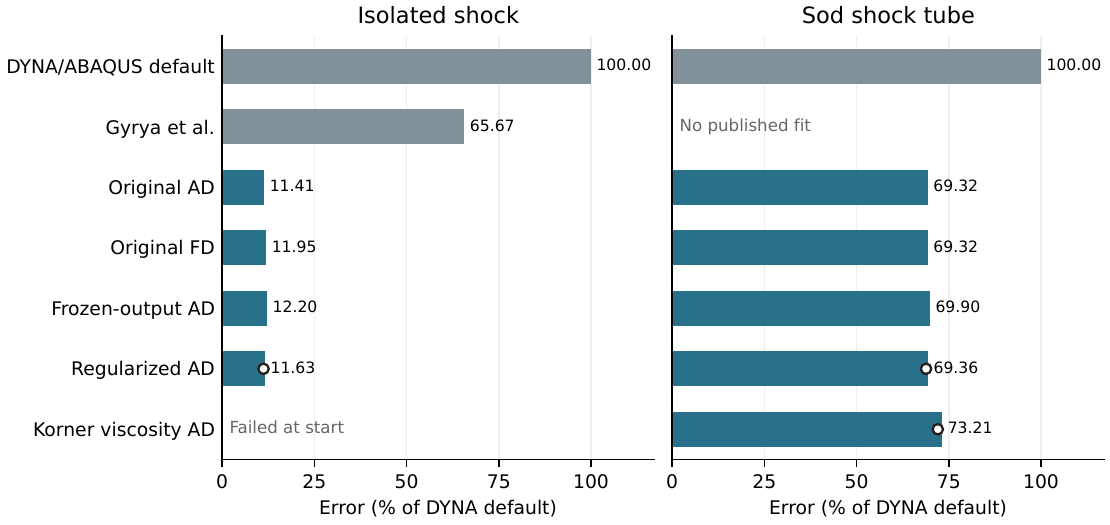}
\caption{Final density error as a percentage of the DYNA/ABAQUS default for each flow. The open circle gives the error in the solver that chose the coefficients. The bar gives the error in the original solver at those same coefficients. On the isolated shock (left), the regularized circle lies to the left of the direct AD bar, while the end of the regularized bar lies to its right. Korner viscosity fails at the shared starting values on that flow.}
\label{fig:bars}
\end{figure}

Figure~\ref{fig:bars} puts the five searches on the same scale. For our regularized solver, the error with the selected coefficients in the original solver is within $2\%$ of direct AD on both flows. On Sod, the search using Korner viscosity completes but selects only quadratic viscosity. Those coefficients give an error of $1.1804\times10^{-5}$ in the original solver, $5.61\%$ above direct AD. Multiplying the coefficients by $0.75$ raises the error slightly, to $1.1822\times10^{-5}$.

\section{How the searches select different coefficients}\label{sec:paths}
On the original solver, changing how we calculate the derivative can change the direction of an update even though the error at a given pair of coefficients stays the same. Smoothing the simulation can also change that error. To see both effects, we plot the accepted updates over the error calculated on a separate $21\times21$ grid of coefficient values. The colors in Figs.~\ref{fig:shockpaths} and~\ref{fig:sodpaths} come from the grid. The search evaluates each trial at its own coefficient values.

\subsection{Isolated shock}
\begin{figure}[!htbp]
\centering
\includegraphics[width=.96\linewidth,height=.51\textheight,keepaspectratio]{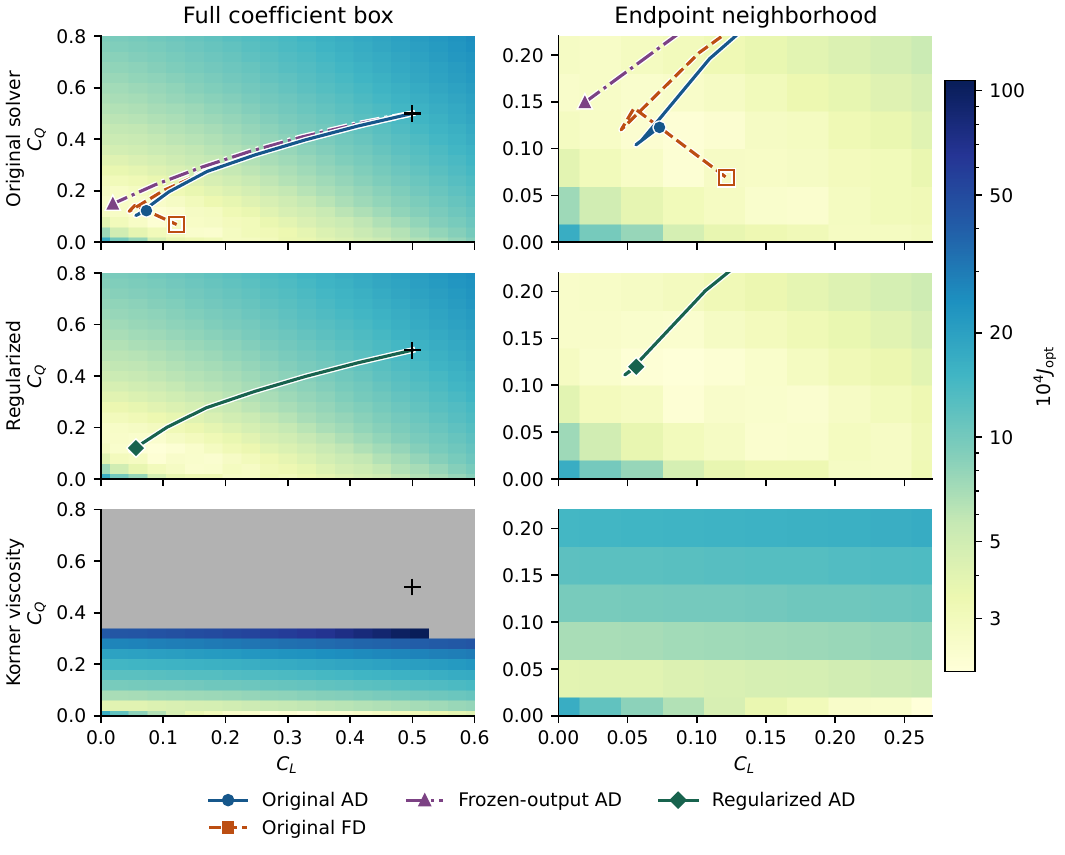}
\caption{Isolated shock. Each path starts at the cross, $(0.5,0.5)$. Color gives the density error in the solver used for that row, in units of $10^{-4}$. The right column enlarges the part of the grid where the runs end. In the top row, three ways of estimating the gradient give different final coefficients on the same surface. Gray cells in the bottom row mark failed simulations, including the starting coefficients.}
\label{fig:shockpaths}
\end{figure}

The three paths in the top row of Fig.~\ref{fig:shockpaths} start at the same cross on the same error surface. The first update takes direct AD and FD to almost the same linear coefficient, $0.4127$ and $0.4126$, respectively. The difference appears near the end. FD stops after eight updates when halving its step no longer produces a decrease. Direct AD continues toward less linear and more quadratic viscosity until it reaches the limit of 100 updates. The extra steps reduce its error by $4.5\%$ relative to FD. Freezing quantities in the backward calculation takes the search still farther toward the quadratic axis, where it stops after seven updates with a larger error.

In the middle row the colors show the error of our regularized solver. Its lowest sampled error is at $(0.09,0.12)$, also the lowest sampled point for the original solver. That regularized grid value, $2.155\times10^{-4}$, is slightly below the $2.161\times10^{-4}$ reached by its search. At each completed isolated-shock endpoint we also checked the gradient by finite differences in the solver used for that search. After accounting for the bounds, each gradient norm exceeded the $10^{-8}$ stopping tolerance. In the bottom row, the gray region contains the common start. Only 186 of the 441 runs with Korner viscosity reach the final time. The smallest error among those runs is $2.109\times10^{-4}$ at $(0.27,0)$.

\subsection{Sod shock tube}
\begin{figure}[!htbp]
\centering
\includegraphics[width=.96\linewidth,height=.51\textheight,keepaspectratio]{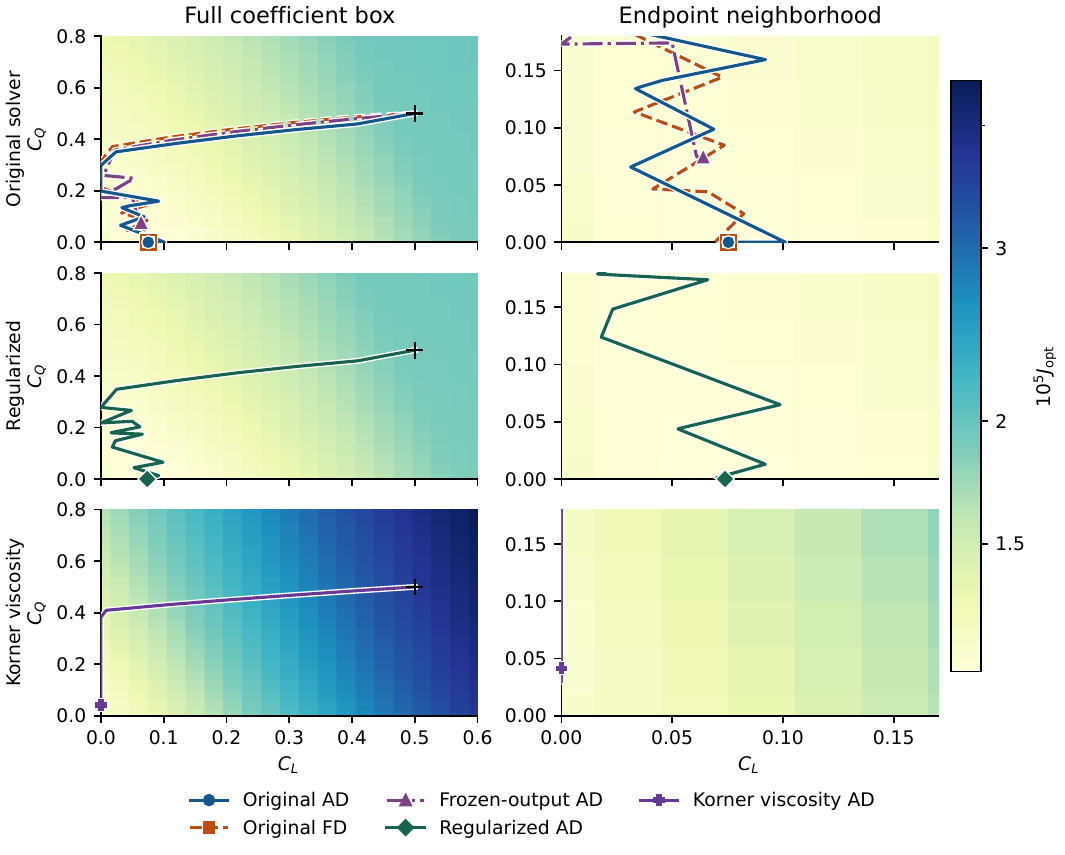}
\caption{Sod shock tube. Color gives the error during the search in units of $10^{-5}$. In the upper-right enlargement the direct AD and FD paths end almost together on the horizontal axis ($C_Q=0$). Our regularized search also reaches that axis (middle row). With Korner viscosity the path ends on the vertical axis ($C_L=0$, bottom row).}
\label{fig:sodpaths}
\end{figure}

On Sod all three forward models reach the final time at all 441 sampled coefficient choices. The enlargements in Fig.~\ref{fig:sodpaths} show which coefficient each model retains as the viscosity weakens. For the original and our regularized solver, the lowest sampled error is on the horizontal axis, at $(0.09,0)$. Direct AD, FD and our regularized search all reach that axis. The frozen gradient stops with both coefficients positive. For Korner viscosity the lowest sampled error is on the vertical axis, at $(0,0.04)$, and the search ends nearby at $(0,0.04158)$. At the endpoints of direct AD and of both regularized models, independent finite differences gave gradients below the stopping tolerance after accounting for the coefficient bounds.

\subsection{Accuracy at a given computational cost}
\begin{figure}[!htbp]
\centering
\includegraphics[width=.94\linewidth,height=.53\textheight,keepaspectratio]{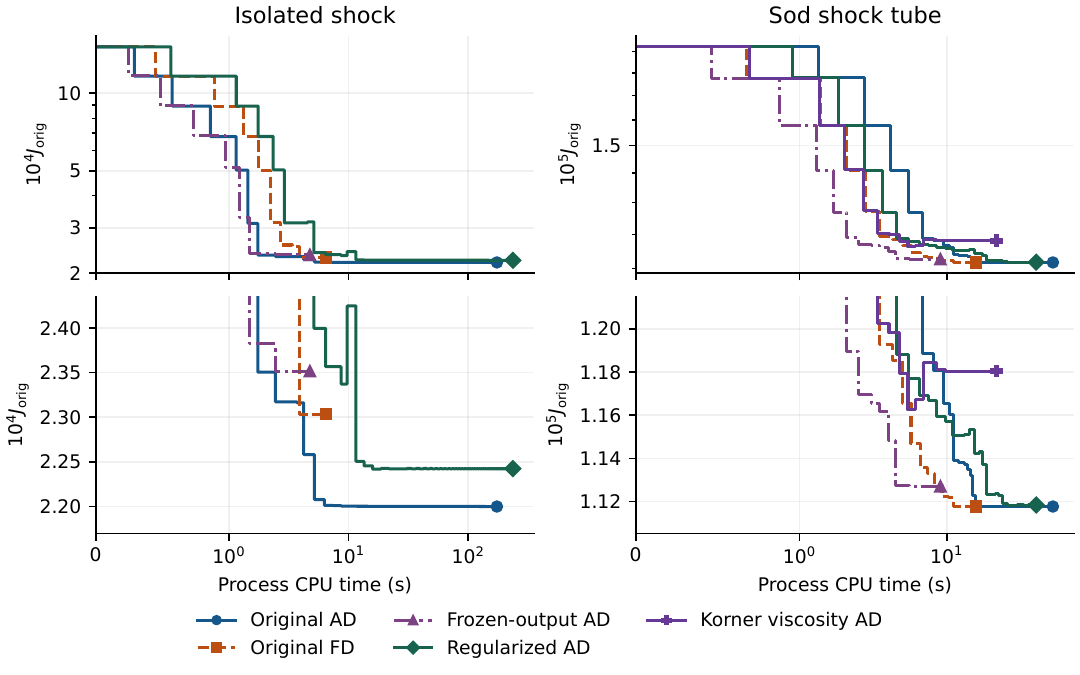}
\caption{Error in the original solver after each accepted update versus single-thread CPU time. The upper panels show the entire search, and the lower panels enlarge the final errors. On the isolated shock (left), direct AD continues to improve after FD has stopped. On Sod (right), FD finishes sooner with almost the same density error as direct AD. Each final symbol includes the time spent deciding to stop.}
\label{fig:time}
\end{figure}

The first few updates remove most of the isolated-shock error in every search that starts successfully (Fig.~\ref{fig:time}, upper left). The enlargement below it shows what the extra computation buys. FD stops after $6.5$ CPU seconds. Direct AD takes $173.6$ seconds and continues to reduce the error after FD has stopped. Our regularized search also uses all 100 updates and takes $236.2$ seconds. Frozen-output AD stops after $4.7$ seconds with the largest error of the four.

On Sod, FD reaches nearly the same accuracy as direct AD in $15.8$ CPU seconds compared with $52.6$. With just two coefficients, one FD gradient requires at most four perturbed forward runs. The timing includes the first simulation, derivative calculations, rejected trial steps and the decision to stop, all on one CPU thread. The independent runs used to draw the error surfaces and evaluate $\orig$ are outside these times. Stopping both searches at the same time can change which one is ahead. At ten CPU seconds on Sod, our regularized search has reached an original-solver error of $1.157\times10^{-5}$, below the $1.165\times10^{-5}$ reached by direct AD. By the end of the searches direct AD is slightly ahead.

\section{Sensitivity study}\label{sec:whichchange}
We were surprised that the original solver outperformed the regularized ones and wondered if this result generalizes for other parameter choices. We vary four: 
First, the exponent $p$ in Eq.~\eqref{eq:smoothstep} controls how closely the timestep approaches the original minimum. 
Second, the relative width $\epsilon$ sets the velocity interval for smoothing, the offset in the sound speed, and the distance over which we smooth the exact density jump (Eqs.~\eqref{eq:velocity-width}, \eqref{eq:smooth-sound-speed}, and~\eqref{eq:hinge}).  
Third, the number of moving cells $N$ sets how finely we resolve the front and how many cell averages enter the error in Eq.~\eqref{eq:score}. 
Finally, the initial values of the linear and quadratic viscosity coefficients $C_L$ and $C_Q$ in Eq.~\eqref{eq:pressure} set where gradient descent begins. 
For the isolated shock, only the starting point changed which method performed best. For the Sod shock tube, the best method changed on the finest mesh. The widest smoothing interval increased the error with our regularized search on both flows.

We changed one setting at a time from $p=256$, $\epsilon=10^{-6}$, $N=512$, and $(C_L,C_Q)=(0.5,0.5)$. For each setting we ran gradient descent with the stopping rules of Section~\ref{sec:treatments}, allowing up to 100 accepted updates at the same Courant factor of $0.5$. Of the 92 distinct settings, 80 searches returned coefficients, including 19 that reached the update limit. In the other 12 the isolated-shock simulation with Korner viscosity failed at the start. We ran the original solver on the same mesh with each choice of coefficients. In the four figures, a bar gives the resulting density error and an open circle gives the error in the smooth simulation that chose the coefficients. In each group, 100\% is the direct AD error for the same flow, mesh, and starting coefficients. For the timestep exponent and smoothing width comparisons, this is $2.200\times10^{-4}$ on the isolated shock and $1.118\times10^{-5}$ on Sod. We report how much the error changed and whether a different search gave the smallest error.

\begin{figure}[!htbp]
\centering
\includegraphics[width=\linewidth]{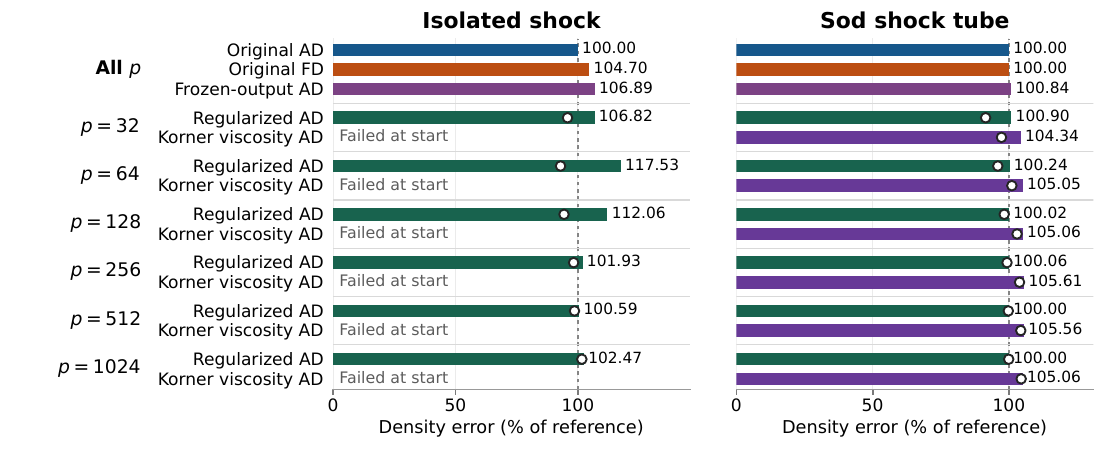}
\caption{Effect of the timestep exponent on the final density error. The three original-solver searches are independent of $p$ and appear once at the top. Our regularized search came closest to direct AD on the isolated shock at $p=512$. Each bar gives the error in the original solver. An open circle gives the error during a smooth search at its final coefficients. Korner viscosity failed at the common start on the isolated shock at every exponent.}
\label{fig:sens-power}
\end{figure}

\paragraph{Timestep exponent.}
The isolated-shock error did not fall steadily as we made the timestep closer to the minimum (Fig.~\ref{fig:sens-power}). In the original solver, the coefficients selected by our regularized search gave $17.53\%$ more error than direct AD at $p=64$, $0.59\%$ more at $p=512$, and $2.47\%$ more at $p=1024$. Direct AD gave the smaller error at all six exponents. On Sod, our regularized error stayed within $0.90\%$ of direct AD at all six exponents. At $p=1024$ their errors agreed to within $0.001\%$. The Sod error with coefficients from the Korner searches ranged from $4.34\%$ to $5.61\%$ above direct AD.

\begin{figure}[!htbp]
\centering
\includegraphics[width=\linewidth]{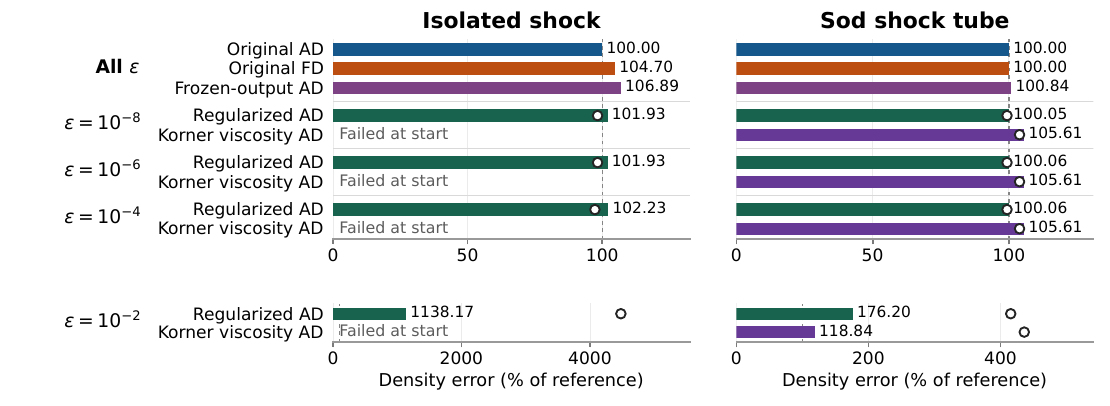}
\caption{Effect of the relative smoothing width. The bottom pair of axes has separate scales to show the errors at $\epsilon=10^{-2}$ while keeping the three narrower widths readable. The three narrow widths give nearly coincident results. Bars, circles, and the 512-cell reference follow Fig.~\ref{fig:sens-power}.}
\label{fig:sens-width}
\end{figure}

\paragraph{Relative smoothing width.}
Across $\epsilon=10^{-8},10^{-6},10^{-4}$, the errors obtained with our regularized search differed by less than $0.30\%$ on the isolated shock and $0.02\%$ on Sod (Fig.~\ref{fig:sens-width}). At $\epsilon=10^{-2}$, the reference density is rounded over a distance of $5.12$ initial cell widths on either side of a jump on the 512-cell mesh. On both flows the search now drove both coefficients to their upper bounds, $(0.6,0.8)$. In the original solver the error was $11.2$ times as large on the isolated shock and $1.76$ times as large on Sod as with the usual width of $10^{-6}$. Widening the smoothing this far affected both the simulation and the density against which the search measured it.

\begin{figure}[!htbp]
\centering
\includegraphics[width=\linewidth]{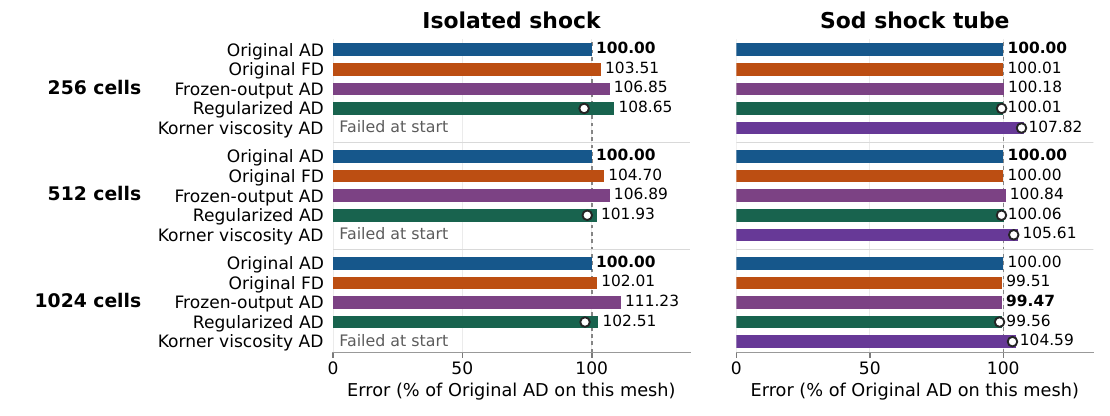}
\caption{Effect of mesh resolution. For each group we chose the viscosity coefficients by gradient descent on the indicated number of cells. On each flow, the direct AD error on that mesh is 100\%. For example, on 1024 cells the regularized search gives $99.56\%$ of the direct AD error on Sod. Bold marks the lowest error on each mesh.}
\label{fig:sens-mesh}
\end{figure}

\paragraph{Number of cells.}
Does the advantage of direct AD on 512 cells carry over when we choose the coefficients anew on another mesh? We repeated the searches on 256, 512, and 1024 cells and measured the error on each respective mesh (Fig.~\ref{fig:sens-mesh}). With direct AD, refining from 256 to 1024 cells reduced the error by a factor of four on the isolated shock and seven on Sod. On the isolated shock our regularized search gave $8.65\%$, $1.93\%$, and $2.51\%$ more error than direct AD, respectively. The ordering changed on Sod. The difference was less than $0.07\%$ on both coarser meshes. On 1024 cells the regularized search gave $0.44\%$ less error than direct AD after both reached the 100-update limit. Frozen-output AD did best there, $0.53\%$ below direct AD.

\begin{figure}[!htbp]
\centering
\includegraphics[width=\linewidth]{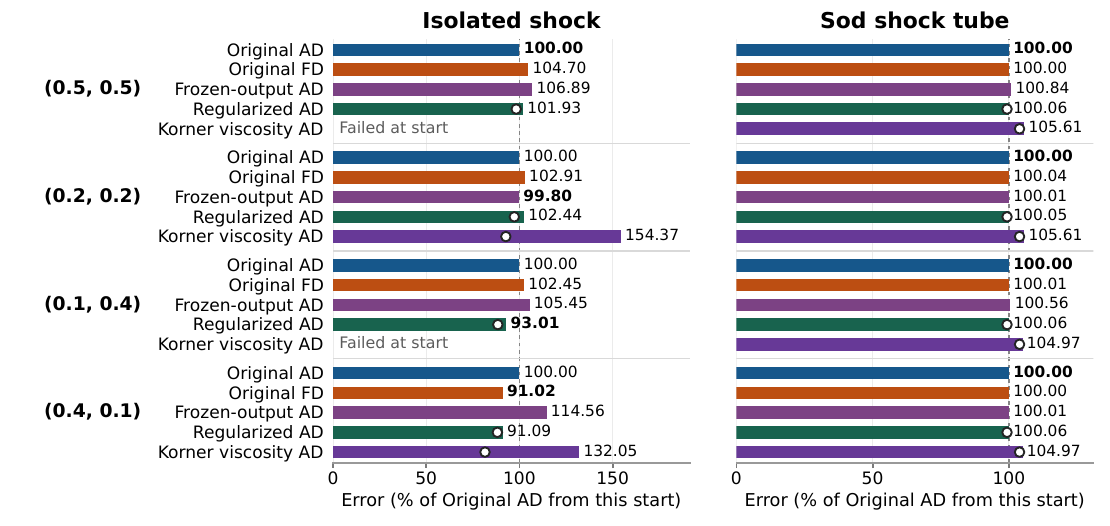}
\caption{Effect of starting the searches at different linear and quadratic viscosity coefficients $(C_L,C_Q)$. Within each group, 100\% is the error obtained by direct AD from the indicated starting coefficients on that flow. Bold marks the smallest error before rounding. The left panel has a different best method in each group.}
\label{fig:sens-start}
\end{figure}

\begin{figure}[!htbp]
\centering
\includegraphics[width=\linewidth]{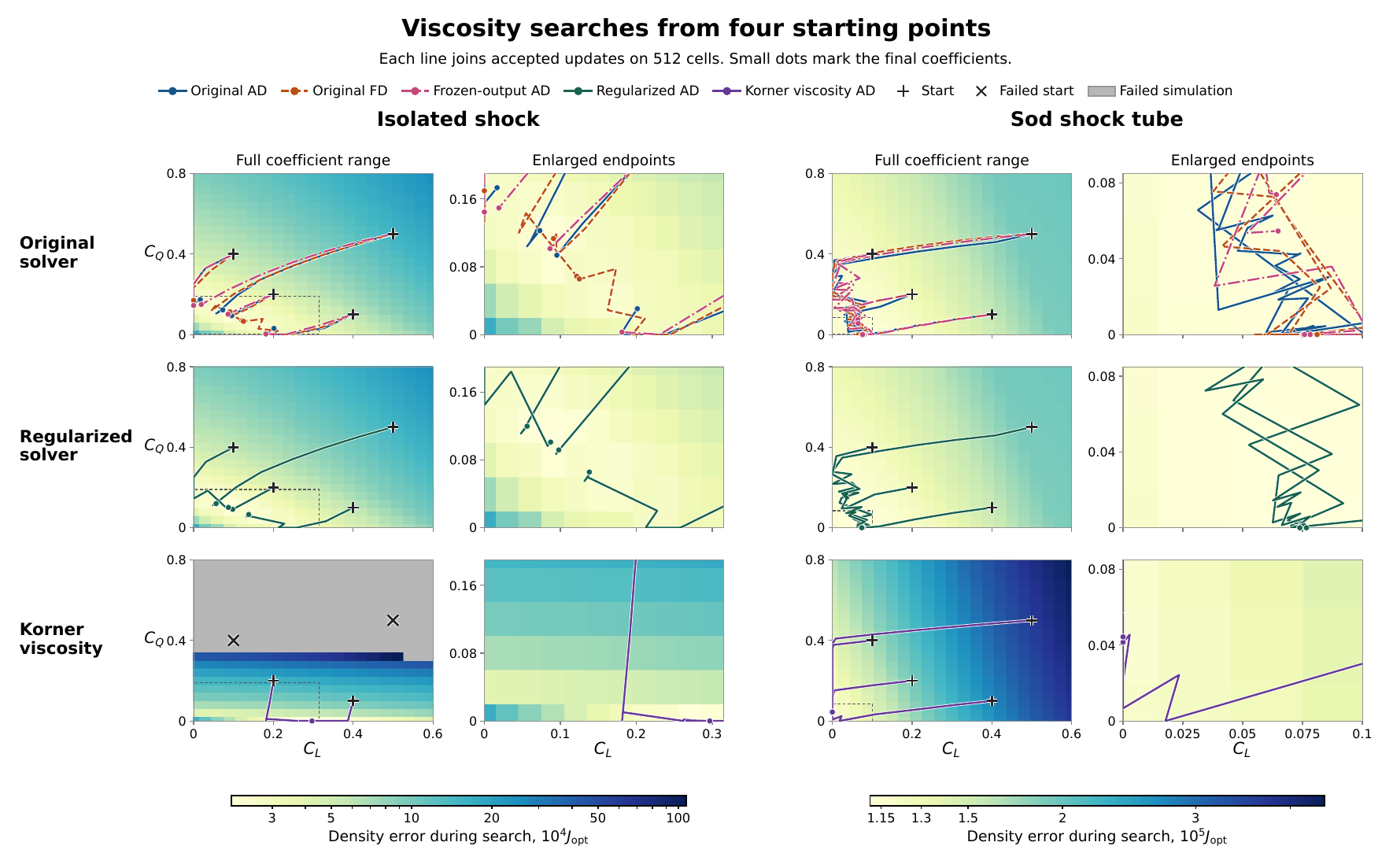}
\caption{Search paths from the four starting points on 512 cells. For each flow, the left column shows the full coefficient range and the right column enlarges the marked region. Each line joins successive accepted updates, from a plus sign at the start to a dot at the final coefficients. The background gives the density error in the solver used for that row. Gray marks failed simulations and crosses mark failed starts.}
\label{fig:sens-start-paths}
\end{figure}

\paragraph{Starting viscosity coefficients.}
On the isolated shock, each starting point favored a different search (Fig.~\ref{fig:sens-start}). Direct AD gave the smallest error from $(0.5,0.5)$, frozen-output AD from $(0.2,0.2)$, our regularized search from $(0.1,0.4)$, and finite differences from $(0.4,0.1)$. From $(0.1,0.4)$ our regularized search gave $6.99\%$ less error than direct AD. The lowest error across all starts came from frozen-output AD at $(0.2,0.2)$, $0.20\%$ below the best direct AD result. On Sod, the four starts changed the error by less than $0.003\%$ for direct AD and $0.02\%$ for our regularized search. Figure~\ref{fig:sens-start-paths} shows how the coefficients changed at each accepted update from the four starting points.

\begin{figure}[!htbp]
\centering
\includegraphics[width=\linewidth]{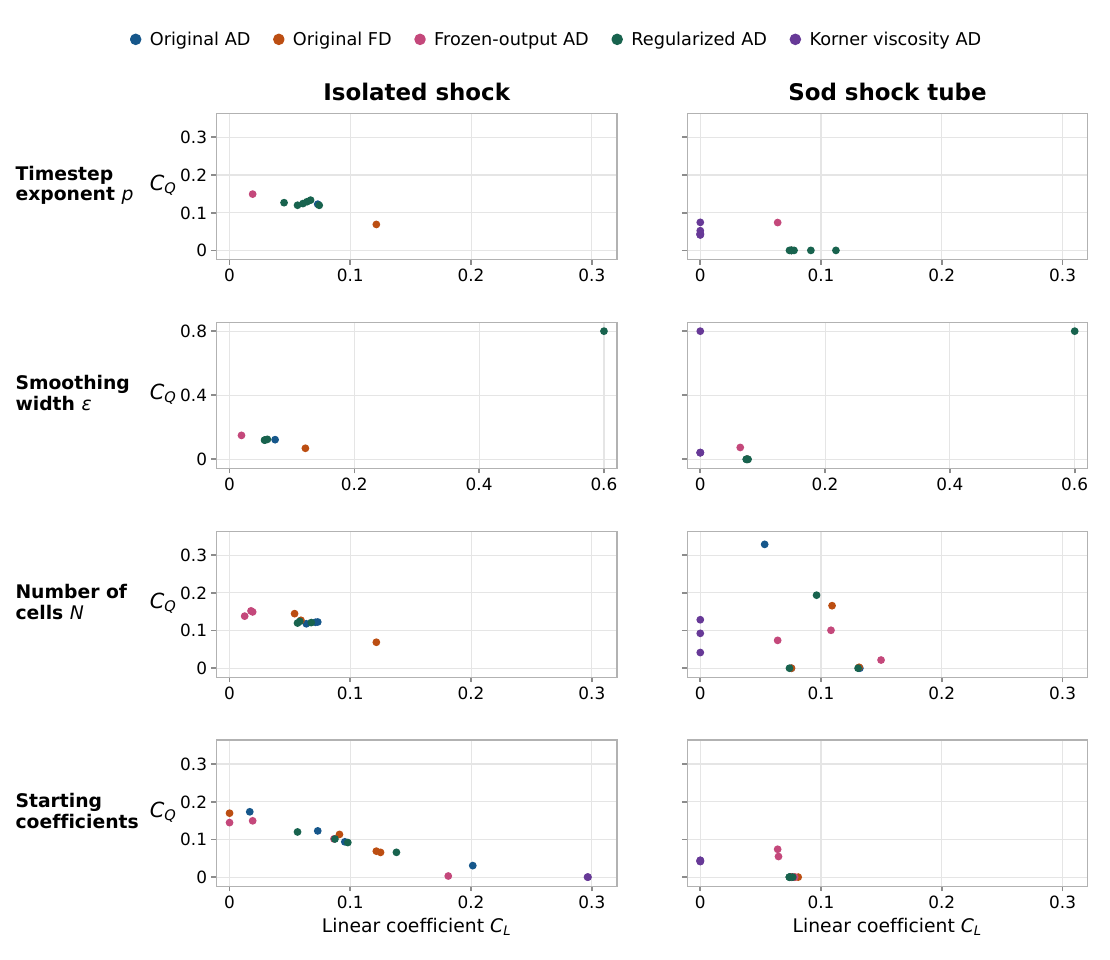}
\caption{Final linear and quadratic viscosity coefficients for the isolated shock (left) and Sod (right). Each panel pools all values tested in one experiment from Figs.~\ref{fig:sens-power}--\ref{fig:sens-start}. Each dot is the final $(C_L,C_Q)$ from a completed search. Color identifies the method. Dots at the same location overlap. The smoothing-width panels extend to the upper coefficient bounds.}
\label{fig:sens-coefficients}
\end{figure}

Figure~\ref{fig:sens-coefficients} shows how far the selected coefficients spread as we vary one setting at a time. Changing the starting coefficients spread the direct AD results across a wider range on the isolated shock than on Sod. On the isolated shock, its four choices of $C_L$ ranged from $0.017$ to $0.201$. On Sod they all lay between $0.0750$ and $0.0754$, with $C_Q=0$ in every case.
The reason for the strong dependence upon the starting point for the isolated shock is its complicated loss landscape. The density error rises steeply across a narrow valley but changes little along it, so gradient descent advances slowly and the coefficients selected after 100 updates still depend on where the search began.

\section{Discussion and conclusions}
How much artificial viscosity does a simulated shock need? Too little leaves oscillations behind the front, and too much spreads a sharp density jump over several cells~\cite{albright}. We chose the linear and quadratic viscosity coefficients by comparing the computed density with the exact density for two flows. In the first, a single shock triples the density of the gas it passes through. In the Sod shock tube, the gas also expands on one side and a second density jump separates the two gases~\cite{sod}.

We used gradient descent to reduce the final density error and compared five ways to estimate how that error changes with each coefficient. Finite differences reran the original solver with slightly different coefficients. Direct automatic differentiation (AD) applied the chain rule through the original simulation. A third method ran the same simulation but held the speeds in the viscosity law, the timesteps, and the reference densities fixed when computing the derivatives. The last two methods let us ask whether smoothing the calculation would help gradient descent. In our version, we rounded the onset of viscosity in compression and smoothed the sound speed, the timestep rule, and the comparison with the exact density. We applied AD to this version and to one that differed only in its viscosity law, which we adapted from Korner et al.~\cite[Sec.~3.2]{korner}.

We tested the coefficients from each completed search in the original solver. From the common start $(0.5,0.5)$ on 512 cells, direct AD gave the smallest density error on both flows, even though the slope of the original viscosity law changes abruptly at the onset of compression. Our smooth simulation came close. Its coefficients gave $1.93\%$ more error on the isolated shock and $0.06\%$ more on Sod. On Sod, finite differences and direct AD selected linear viscosity alone, while the search with Korner's law selected quadratic viscosity alone.

We ran a sensitivity study to test if these results generalize. Varying the timestep exponent, smoothing width, and mesh size did not change which method performed best on the isolated shock. When we widened the smoothing interval from the usual width to several cells, the coefficients from our regularized search increased the error in the original solver by a factor of $11.2$ on the isolated shock and $1.76$ on Sod. On the finest Sod mesh, frozen-output AD gave $0.53\%$ less error than direct AD.

The starting coefficients mattered on the isolated shock, where each of the four starts favored a different method. This sensitivity is not unexpected because gradient descent follows the slope at the current coefficients and can get caught in local minima or advance slowly along a narrow valley. On Sod, direct AD selected nearly the same linear coefficient from every start and set the quadratic coefficient to zero each time. 

Overall, AD performed very well. Across all four starts on 512 cells, using AD directly on the original solver reduced the density error relative to the DYNA/ABAQUS defaults~\cite[Eq.~(46)]{albright} by $87$--$89\%$ on the isolated shock and by $31\%$ on Sod.

\begingroup
\bibliographystyle{unsrt}
\bibliography{paper}
\endgroup

\end{document}